\PassOptionsToPackage{table}{xcolor}
\PassOptionsToPackage{hyphens}{url}
\documentclass{article}
\usepackage[T1]{fontenc}
\usepackage{iclr2027_conference,times}
\usepackage{amsmath,amssymb,booktabs,graphicx}
\usepackage[table]{xcolor}
\usepackage{url,hyperref}
\definecolor{iccvblue}{rgb}{0.21,0.49,0.74}
\definecolor{myred}{HTML}{A33B3B}
\definecolor{ourpurple}{HTML}{7656A6}
\hypersetup{colorlinks=true,citecolor=iccvblue,linkcolor=myred,urlcolor=ourpurple,pdftitle={The Scalpel Edit: Targeted Weight Editing for LLM Rankers in Tencent Yuanbao Search}}
\newcommand{\R}{\mathbb R}
\newcommand{\pnr}{\mathrm{PNR}}
\newcommand{\edit}{Direct Edit}
\newcommand{\base}{Base}
\newcommand{\fullft}{Full FT}
\newcommand{\masked}{Masked FT}
\newcommand{\bfcast}{\operatorname{BF16}}
\newcommand{\clip}{\operatorname{clip}}
\newcommand{\silu}{\operatorname{SiLU}}
\newcommand{\figcap}[1]{\caption{#1}}
\makeatletter
\let\tableinput\@@input
\makeatother
\title{The Scalpel Edit: Targeted Weight Editing for LLM Rankers in Tencent Yuanbao Search}
\author{%
    \normalfont
    \parbox[t]{\dimexpr\textwidth-2\tabcolsep\relax}{%
        \centering
        \normalfont
        \textbf{Ganglin Bao} \quad
        \textbf{Dezhi Ye}\thanks{Corresponding author: \texttt{dezhiye@tencent.com}} \quad
        \textbf{Jiahao Cao} \quad
        \textbf{Aiting Liu} \quad
        \textbf{Chao Deng}
        \\[6pt]
        \textbf{Jie Liu} \quad
        \textbf{Haijin Liang} \quad
        \textbf{Haibo Shi} \quad
        \textbf{Jin Ma}
        \\[10pt]
        Yuanbao Team, Tencent
    }%
}
\iclrfinalcopy
\begin{document}
\maketitle
\lhead{\raisebox{-2pt}{\includegraphics[height=13pt]{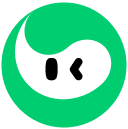}}\hspace{6pt}\normalfont\normalsize\sffamily\bfseries\itshape Tencent Yuanbao}
\begingroup
\setlength{\parskip}{4pt}
\setlength{\textfloatsep}{12pt plus 2pt minus 2pt}
\setlength{\intextsep}{10pt plus 2pt minus 2pt}
\setlength{\floatsep}{10pt plus 2pt minus 2pt}
\setlength{\abovecaptionskip}{6pt}
\vspace{-6pt}

\begin{abstract}
Tencent Yuanbao Search serves general queries alongside specialist requests in finance, medicine, and law. Adapting a shared search ranker to one vertical can hurt ranking quality on general queries. We introduce the Scalpel Edit, a post-training method that updates selected weights of an LLM ranker without changing how it scores documents at inference. We specify which score gaps to change and which to preserve. A regularized least-squares fit targets margins derived from satisfaction grades on vertical queries while penalizing changes to relative scores on separate reference queries. We evaluated the method on two checkpoints from Tencent Yuanbao Search. In Vertical 1, the edit changed 0.158\% of the values stored in a 1.32B-parameter ranker. Relative to the base, the positive-to-negative ratio (PNR) rose by 4.90\% on random target queries and fell by 0.36\% on random general queries. Estimated GPU-hours were 87.5\% lower than for one historical full fine-tuning run. In Vertical 2, we edited only the scoring head and screened candidates on four replay panels. After refitting, PNR rose by 1.62\% on the primary collection and by 0.19\% on random general queries. In a separate two-week online A/B test, expert-rated Good/Same/Bad (GSB) increased by 14.4\% and the bad-case rate fell by 18.2\% relative to the control. These findings highlight the potential of direct weight editing as an efficient alternative to full fine-tuning for vertical specialization in large-scale search systems.
\end{abstract}

\section{Introduction}
Tencent Yuanbao Search uses one ranker for general queries and specialized requests. What makes a result useful varies across these requests. An earnings report can name the right company and cite the right measure but cover the wrong quarter. For a medical query, a clinical guideline may be more useful than a newer commentary. Freshness and source restrictions also matter in other AI search systems \citep{perplexitysearch,needle2026}.

A separate ranker for each vertical would require maintaining several models and routing queries that span multiple domains. Training a shared ranker on pooled data avoids that routing decision. Yet increasing the share of examples from one vertical can change rankings elsewhere. The training mix alone does not specify which of the ranker's current preferences to retain. We ask how to adapt a ranker already in service to a target vertical while limiting changes on general queries.

The key observation is that the same quantity, a within-query score gap, can express both goals. Consider a player asking how to make a projectile hit more targets. A skill reference lists the extra targets at each level. An overview merely explains what a projectile is. The edit moved the reference ahead of the overview (Figure~\ref{fig:case-pairs}a). On another query, the preferred document also gained score, but an unrelated catalogue gained more and overtook it (Figure~\ref{fig:case-pairs}b). The score of the preferred document rose in both cases. The gap moved in opposite directions.

The Scalpel Edit uses two sources of evidence to update a single checkpoint. Satisfaction grades specify desired gaps on target queries. On reference queries, the base ranker supplies the relative scores to preserve. A regularized least-squares fit balances these objectives. For the scoring head, the change in the latent score is linear in the weight update when the backbone is fixed. For the final transformer block, we approximate the response locally and evaluate the combined update after export. Pairwise comparisons enter the fit, but the deployed ranker still scores each candidate independently.

Across all verticals, we required each adapted ranker to retain at least 99.5\% of its base ranker's positive-to-negative ratio (PNR) on general queries. We evaluated two verticals using separate base checkpoints. In Vertical 1, we compared editing the scoring head and final transformer block with full and masked fine-tuning (Section~\ref{sec:vertical1}). The edit raised PNR from 3.3069 to 3.4690 on random target queries. On General Random, PNR fell from 4.3980 to 4.3820, retaining 99.64\% of the base value. In Vertical 2, we compared head-only updates and applied the same retention threshold to each of four development replay panels (Section~\ref{sec:vertical2}). For both methods, the candidate with the largest target gain failed the replay check. After refitting, the selected direct edit raised PNR from 2.7729 to 2.8178 on the primary held-out collection. The Vertical 1 edit used an estimated 1.90 GPU-hours versus 15.23 for one earlier full fine-tuning run. This 87.5\% reduction in estimated compute makes it less costly to try another update. In a separate online A/B experiment, the edited ranker improved the expert-rated Good/Same/Bad (GSB) metric by 14.4\% and reduced the bad-case rate by 18.2\% relative to the control. These gains show that direct weight editing can improve search quality in production without adding a specialist model to the serving path.

\begin{figure}[htbp]
\centering\includegraphics[width=\linewidth]{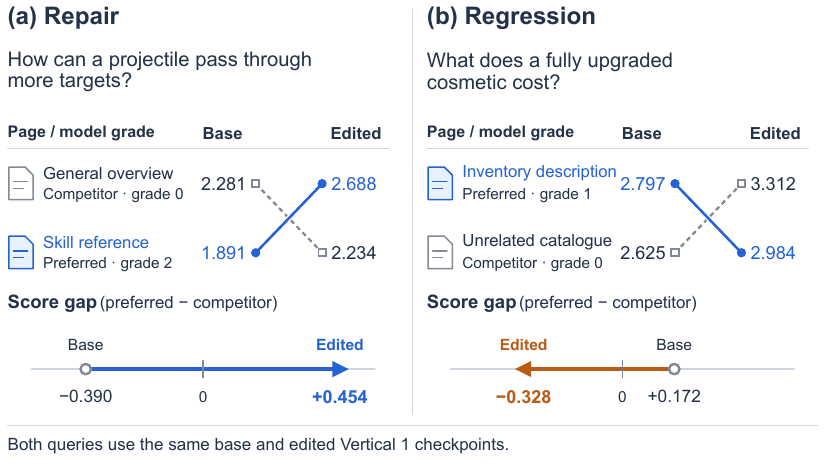}
\figcap{Two held-out game queries illustrate a correction (a) and a regression (b) after the same edit. Lines track ranks, not score differences. The lower panels show the exported score of the document with the higher satisfaction grade minus its competitor's score. We selected these examples to illustrate the two outcomes, not to estimate their frequency.}
\label{fig:case-pairs}
\end{figure}

\section{The Scalpel Edit}
\label{sec:method}
The Scalpel Edit updates selected weights of a trained ranker. Both studies start from LLM ranking checkpoints \citep{unirank,yang2025qwen3}. Each checkpoint predicts several objectives in one forward pass, with a separate scoring vector for each objective. We use the satisfaction score to rank documents. Each forward pass takes a query and one candidate document as input.

\paragraph{Fitting and ranking scores.}
For query--document input $i$, let $h_i\in\R^{2048}$ denote the final normalized representation of the last nonpadding token. We fit the edit to the latent score $z_i$, which is linear in the scoring vector $w$. The satisfaction head maps $z_i$ to the output score $s_i$ through five learned cutpoints $c_1,\ldots,c_5$:
\begin{equation}
 z_i=w^\top h_i,\qquad s_i=5-\sum_{k=1}^{5}\sigma(c_k-z_i).
 \label{eq:score}
\end{equation}
Here $\sigma$ is the logistic sigmoid. The cutpoints remain fixed. In exact arithmetic, $s_i$ increases strictly with $z_i$, so both scores induce the same order. Finite precision can introduce ties. We therefore evaluate the output scores of the exported model. Figure~\ref{fig:ranker} shows where the Vertical 1 edit acts.

\begin{figure}[!ht]
\centering
\includegraphics[width=\linewidth]{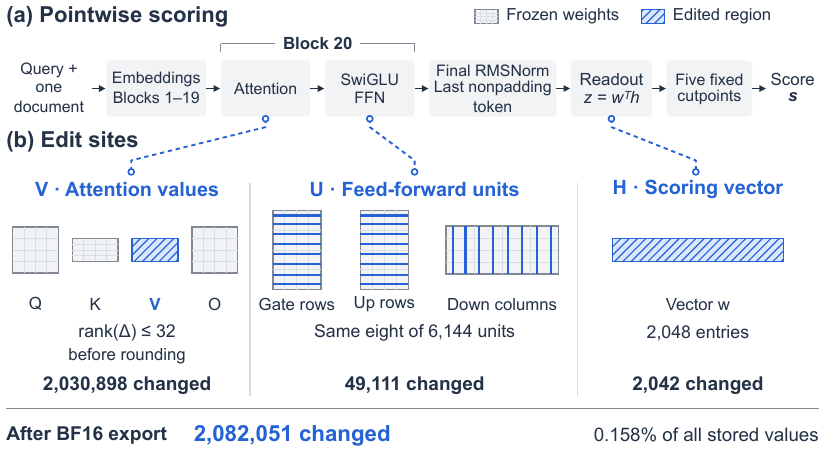}
\figcap{Scoring path and editable weights in Vertical 1. Solid arrows trace one query--document input. Dashed lines identify the attention value projection (V), eight feed-forward units (U), and the scoring head (H). Blue indicates editable regions. Counts refer to values that differ from the base after BF16 export. The diagram omits fixed normalization and residual paths within the block.}
\label{fig:ranker}
\end{figure}

\paragraph{Target preferences.}
The satisfaction grades used for supervision are distinct from the five cutpoints in Eq.~\ref{eq:score}. Each document receives a grade $g_i\in\{0,1,2,3\}$. For two documents from the same query, we denote the higher- and lower-graded documents by $H$ and $L$, respectively. We exclude pairs with equal grades. The base gap is $d^0_{HL}=z_H^0-z_L^0$, and the desired margin is $a_{HL}=\min\{g_H-g_L,2\}$. A base gap of $-0.4$ falls short of a margin of 1 by 1.4. The three Vertical 1 fits translate this discrepancy into different update targets (Appendix~\ref{app:fits}).

\paragraph{Preserving relative scores.}
For each component, let $\theta$ denote the update coefficients and $\phi_i$ the features that describe the score response, $\Delta z_i\simeq\phi_i^\top\theta$. We measure changes from the base checkpoint for the head and attention fits. For the joint fit, the starting point is the checkpoint with the original eight units removed.

Each row of $F$ is a target pair's feature difference $(\phi_H-\phi_L)^\top$. We construct $P$ from a separate pool of reference queries. For each query, we subtract the mean feature vector of its candidates from each candidate's vector. Centering removes any score shift common to the entire list. For a query with $n$ documents, the sum of squared centered score changes equals the sum of squared changes in all unordered pairwise gaps divided by $n$. The fit can therefore penalize changes in every gap without explicitly forming all reference pairs.

\paragraph{Fitting the update.}
For each component, we solve
\begin{equation}
 \min_\theta\ \underbrace{\|\Omega^{1/2}(F\theta-b)\|_2^2}_{\mbox{\footnotesize repair preferred orderings}}
 +\mu\underbrace{\|P\theta-u\|_2^2}_{\mbox{\footnotesize preserve relative scores}}
 +\lambda\underbrace{\|\theta\|_2^2}_{\mbox{\footnotesize limit update size}} .
 \label{eq:edit}
\end{equation}
The vector $b$ specifies the requested changes in target gaps. The diagonal matrix $\Omega$ weights sources and pairs. The reference target $u$ is zero for the head and attention fits. In the joint fit, it restores the centered contribution of the removed units. The coefficient $\mu$ controls the penalty for departing from the base ranker's relative scores, and $\lambda$ controls the size of the update. The reference term favors the base ranking even when the base makes a mistake.

\begin{figure}[htbp]
\centering
\includegraphics[width=\linewidth]{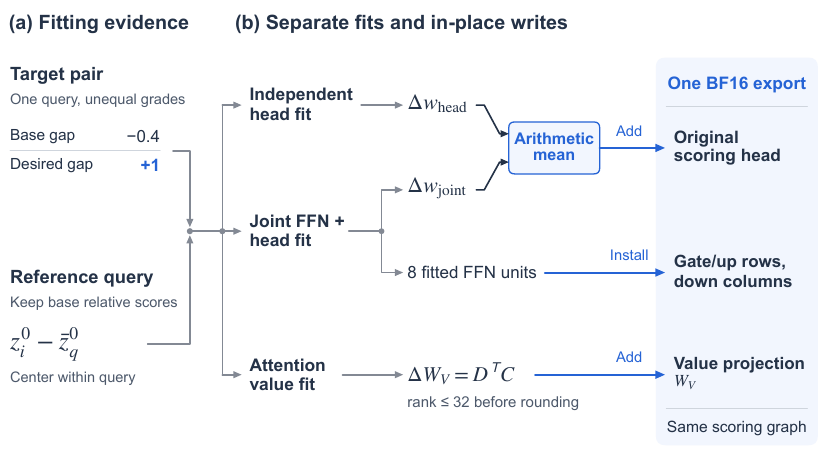}
\figcap{Three fits produce a single Vertical 1 checkpoint. Target pairs specify changes in latent score gaps. Reference queries supply centered base scores. The independent and joint fits each yield a head correction. Only these corrections are averaged. The joint fit also supplies eight replacement units. The attention fit yields a value update of rank at most 32 before rounding. The five edited tensors replace their counterparts in the original model.}
\label{fig:method}
\end{figure}

\subsection{From score gaps to weights}
\label{sec:components}
With the backbone fixed, a head update changes the latent score by exactly $h_i^\top\Delta w$ before rounding. The independent head fit requests only the missing margin, $[a_{HL}-d^0_{HL}]_+$. Pairs that already meet the margin remain in the fit with a target change of zero. Vertical 2 uses only a head update (Section~\ref{sec:vertical2}).

Vertical 1 also edits the final transformer block (Figure~\ref{fig:method}). We replace eight feed-forward units with low average contributions. Their new gates respond to conditions such as time sensitivity and source authority without requiring extra labels at inference. The joint fit estimates the replacement weights and a second head correction together. A separate fit uses activation derivatives to approximate the effect of changing the attention value projection. We restrict this update to rank at most 32 before rounding. Appendix~\ref{app:fits} gives the features, targets, and numerical solution for each fit.

We average the two head corrections, install the replacement units, and add the value update. Each quadratic admits a direct solution, but the fits do not capture all interactions among components or the effects of rounding. We therefore evaluate the complete ranker after BF16 export. The update adds no router or extra scoring pass.

\section{Vertical 1: Target gains and general search quality}
\label{sec:vertical1}
\paragraph{Evaluation design.}
We compared the complete Scalpel Edit (\edit{}) with the unedited checkpoint (\base{}) and two fine-tuning controls. Full fine-tuning (\fullft{}) allowed updates to all weights. Masked fine-tuning (\masked{}) restricted updates to the coordinates where the exported edit differed from \base{}. Both controls used identical samples within each seed. All three methods drew from the same data pool but differed in their targets and weighting. We refit \edit{} on 8,570 target records. A separate reference pool supplied base scores for fitting.

Vertical 1 Random samples queries from the target vertical. General Random covers all intents, including Vertical 1. The two Hard benchmarks contain requests similar to past failures. A model graded the vertical benchmarks, and human assessors graded the general benchmarks. We excluded evaluation queries from fitting. Aggregate vertical results informed earlier component choices, so the study is retrospective. Appendix~\ref{app:v1design} describes the splits and controls.

\subsection{Pairwise ranking}
For each exact query, we compare all unordered pairs of documents with different satisfaction grades. Let $C$, $I$, and $T$ count correct orders, incorrect orders, and score ties across queries. The positive-to-negative ratio (PNR) assigns half of each tie to each side:
\begin{equation}
\pnr=(C+T/2)/(I+T/2).
\label{eq:pnr}
\end{equation}
Higher PNR indicates better agreement with the grades. Pooling gives more weight to queries with more eligible pairs.

\begin{table}[htbp]
\centering\small\setlength{\tabcolsep}{3pt}
\begin{tabular*}{\linewidth}{@{\extracolsep{\fill}}lrrrr@{}}
\toprule
& & & \multicolumn{2}{c}{Fine-tuning (4:1)}\\
\cmidrule(l){4-5}
Benchmark & Base & Direct Edit & Full FT & Masked FT\\
\midrule
\tableinput tables/ranking.tex
\bottomrule
\end{tabular*}
\figcap{Pooled PNR on four-grade satisfaction labels. Both fine-tuning controls sample Vertical 1 Random and Vertical 1 Hard at a 4:1 ratio. Each fine-tuning entry averages the PNRs of three seeds. Bold marks the highest value in each row. Appendix~\ref{app:intervals} reports paired intervals.}
\label{tab:vertical1}
\end{table}

\edit{} outperformed all three comparators on Vertical 1 Random (Table~\ref{tab:vertical1}). The PNR gain over \base{} was 0.1621 (95\% interval $[0.0270,0.3001]$, Figure~\ref{fig:metric-intervals}). The gains over \fullft{} and \masked{} were 0.1823 ($[0.0598,0.3074]$) and 0.2012 ($[0.0932,0.3123]$), respectively.

\begin{figure}[htbp]
\centering\includegraphics[width=\linewidth]{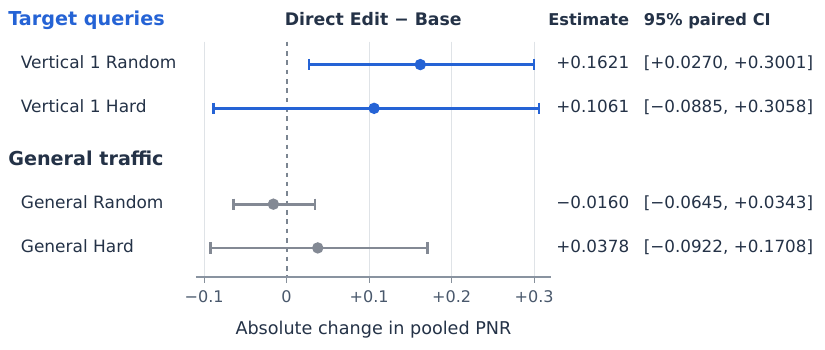}
\figcap{Difference in pooled PNR between Direct Edit and Base. Points show absolute differences computed before rounding. Bars show 95\% intervals from 10,000 paired query resamples. Only the interval for Vertical 1 Random excludes zero.}
\label{fig:metric-intervals}
\end{figure}

On Vertical 1 Hard, \edit{} again had the highest point estimate, but the interval for the gain over \base{} included zero ($+0.1061$, 95\% interval $[-0.0885,0.3058]$). The intervals against both fine-tuning controls also included zero.

On general traffic, the direction of the change depended on the sample. Relative to \base{}, PNR fell by 0.0160 on General Random ($[-0.0645,0.0343]$) and rose by 0.0378 on General Hard ($[-0.0922,0.1708]$). Both intervals allow for a decline in general search quality.

\paragraph{How gains and losses combine.}
On Vertical 1 Random, \edit{} gained 449.5 units of pairwise credit and lost 367.5, for a net gain of 82. On Vertical 1 Hard, longer lists gained more credit than shorter lists lost. Pooled PNR rose, yet mean accuracy with equal weight per query fell from 84.76\% to 84.72\%. Appendix~\ref{sec:pairs} breaks down these changes by pair and query. Appendix~\ref{sec:cases} traces individual documents through the update.

\paragraph{Contribution of the value projection.}
The complete edit had the highest PNR on Vertical 1 Random. The head and feed-forward units alone changed just 2.46\% as many stored values as the complete edit and yielded higher point estimates on the other three benchmarks. All eight paired intervals for adding the value update on the two vertical benchmarks included zero (Appendix~\ref{sec:ablation}).

\subsection{Compute per update}
\label{sec:cost}
From job logs, we estimate that the Vertical 1 edit used 1.90 GPU-hours. One earlier full fine-tuning run in the same model lineage used an estimated 15.23 GPU-hours. The 87.5\% reduction refers to allocated GPU time, not elapsed time. The historical run used a larger data pool and differs from the 500-step controls in Table~\ref{tab:vertical1}. Appendix~\ref{app:cost} details the accounting for both jobs.

\section{Vertical 2: Selecting a head under replay constraints}
\label{sec:vertical2}
For Vertical 2, we started from a separate checkpoint. We restricted both methods to the same 2,048 weights in its scoring head. Direct Head Edit fits margin shortfalls and penalizes deviations from the base ranker's relative scores on replay queries. Head FT uses a focal-weighted hinge loss and treats replay examples as labeled data. Both methods used the same fitting pool. We kept known rewrites of each question together. The primary held-out collection contains 749 queries from 693 families. No known family overlapped with the fitting pool.

\paragraph{Development selection.}
A candidate had to improve primary PNR, match or exceed base PNR on the secondary collection, and retain at least 99.5\% of base PNR on each of four replay panels. For each method, we selected the qualifying setting with the highest primary PNR for refitting. If none qualified, we kept the base checkpoint.

For both methods, the setting with the largest primary gain failed the replay check. Of 140 settings per method, seven direct edits and two fine-tuning settings passed all three criteria (Appendix~\ref{app:v2selection}).

\begin{table}[htbp]
\centering\small\setlength{\tabcolsep}{4pt}
\begin{tabular*}{\linewidth}{@{\extracolsep{\fill}}lrrrrrr@{}}
\toprule
& Dev.\ & \multicolumn{3}{c}{Vertical 2 PNR} & \multicolumn{2}{c}{General PNR}\\
\cmidrule(lr){3-5}\cmidrule(lr){6-7}
Method & passed & Primary & $\Delta$ & Secondary & Random & Hard\\
\midrule
\tableinput tables/vertical2.tex
\bottomrule
\end{tabular*}
\figcap{Vertical 2 results after refitting. The second column counts settings that passed development selection. All PNRs use four grades. $\Delta$ is the absolute difference in primary PNR from the Vertical 2 base. Head FT averages three seeds with a primary PNR standard deviation of 0.0024.}
\label{tab:vertical2}
\end{table}

\paragraph{Held-out results.}
On the primary collection, Direct Head Edit gained 0.0449 PNR over the base, compared with 0.0188 for Head FT (Table~\ref{tab:vertical2}). The paired difference between methods was 0.0262 before rounding the individual PNRs (95\% interval $[0.0098,0.0439]$ from 5,000 question-family resamples). Head FT had a slightly higher secondary PNR.

After refitting, we evaluated General Random separately. This check allowed a decline of at most 0.03 PNR units from the base. All selected exports passed. Direct Head Edit raised General Random PNR from 4.3239 to 4.3323. Neither method met all four absolute targets in a separate business evaluation.

\paragraph{Sensitivity to the replay threshold.}
At 99.9\% retention, no Head FT setting qualified. The selected direct edit still gained 0.0157 held-out PNR over the base (Appendix~\ref{sec:vertical2-budget}). The comparison reflects differences in objectives as well as solvers. In an earlier diagnostic, Adam and Cholesky produced identical exported heads when given the same objective (Appendix~\ref{sec:solver}).

\section{Online evaluation}
\label{sec:online-ab}
We ran a two-week A/B test at Tencent Yuanbao Search. The edited ranker and the control each served 5\% of production traffic. The online evaluation addressed two questions: Did experts prefer the results from the edited ranker? How often did the system return a poor result? Table~\ref{tab:online-quality} reports relative changes from the online control.

\begin{table}[htbp]
\centering\small
\begin{tabular}{@{}lr@{}}
\toprule
Online quality metric & Relative change vs.\ control\\
\midrule
Expert-rated GSB & $+14.4\%$\\
Bad-case rate & $-18.2\%$\\
\bottomrule
\end{tabular}
\figcap{Online outcomes for the edited ranker. Higher expert-rated Good/Same/Bad (GSB) and a lower bad-case rate favor the edit. Both changes are relative percentages, not percentage-point differences.}
\label{tab:online-quality}
\end{table}

Expert-rated GSB was 14.4\% higher for the edited ranker. An aggregate preference score can improve even if poor results remain just as frequent. We therefore measured the bad-case rate separately. It was 18.2\% lower for the edited ranker than for the control.

\paragraph{Comparison with the pre-release evaluation.}
The pre-release evaluation used a different judge, comparator, and denominator (Appendix~\ref{sec:lists}). On 2,000 queries, a model judge preferred the Vertical 1 edit to the incumbent on 152 queries and the incumbent to the edit on 97. The resulting net preference was $(152-97)/2{,}000=2.75\%$. This proportion describes a single comparison of two sets of ranked lists. The online GSB result instead measures a relative change from the online control.

\section{Discussion}
\paragraph{Which weights should change?}
Fewer weight changes need not mean fewer ranking changes. On General Random, \fullft{} changed more weights than \edit{} but had smaller gains and losses in pairwise credit (Appendix~\ref{sec:pairs}). The head is a natural starting point for a new vertical because its latent score response is exact with a frozen backbone. Expanding the edit to more layers need not yield an acceptable checkpoint. In an additional Vertical 2 test, we considered four joint fine-tuning candidates and four sequential editing candidates for the head and two value matrices. None passed all development checks, so we retained the base.

\paragraph{Scope of the evidence.}
Both studies used private checkpoints and historical queries. Aggregate Vertical 1 results informed component selection, and we evaluated the Vertical 2 collections repeatedly. The intervals condition on those choices. In Vertical 1, the model that assigned satisfaction grades and the model that judged lists may make similar errors. In Vertical 2, we grouped known rewrites, but five auxiliary sources lack complete family mappings. The studies cover separate checkpoints. How successive vertical edits interact on one checkpoint remains open, as does the comparison with model fusion or pooled multi-vertical retraining.

\section{Related work}
\paragraph{Score gaps in learning to rank.}
RankNet models pairwise preferences from differences in document scores \citep{ranknet}. Margin-MSE trains a student to reproduce a teacher's score gaps \citep{marginmse}. In the Scalpel Edit, the source of the desired gap depends on the query. Satisfaction grades guide changes on target queries, while the ranker itself supplies the reference scores.

\paragraph{Updating retrieval and ranking systems.}
Embedding Surgery modifies indexed document vectors to satisfy ranking constraints while minimizing the size of the change \citep{embeddingsurgery}. MURR uses regularized replay to update a dual encoder without reindexing previously encoded documents \citep{murr}. The Scalpel Edit instead updates the shared weights that score a query and document together. Weight Coding uses an LLM agent to propose executable weight edits for retrieval and ranking \citep{weightcoding}. WeightRec evaluates LLM-generated edit programs on later interactions in sequential recommendation \citep{weightrec}. Here, the weight changes follow from a regularized least-squares fit to target gaps and reference responses.

\paragraph{Preserving behavior during editing.}
ROME and MEMIT write factual associations into transformer weights \citep{rome,memit}. \citet{unifiedediting} formulate both methods as fitting new key--value mappings while retaining selected mappings. AlphaEdit projects updates into a null space to protect selected keys \citep{alphaedit}. Our reference penalty acts on relative document scores. It ignores a common shift within a query but penalizes a change in any gap, even if the ranking stays the same (Eq.~\ref{eq:edit}).

\paragraph{Where edits reside.}
Analyses of cross-encoders trace the components that contribute to relevance scores \citep{pathway}. Transformer-Patcher adds neurons to the last feed-forward layer to correct individual errors \citep{transformerpatcher}. Our Vertical 1 edit reuses eight units, keeping the layer width fixed. The value update uses a low-rank parameterization, as in LoRA \citep{lora}, with one factor fixed by score sensitivities. SERAC consults an external memory of edits at inference \citep{serac}. In a different setting, \citet{handbuilt} constructs transformer weights by hand without fitting labeled examples.

\section{Conclusion}
The Scalpel Edit adapts a shared LLM ranker to a target vertical while retaining a single scoring path. Labeled document pairs specify which preferences should change, while reference queries penalize changes to the relative scores the base ranker already assigns. In Vertical 1, target PNR rose by 4.90\%, but PNR on random general queries fell by 0.36\%. In Vertical 2, the head with the largest development gain failed the replay check. The selected direct edit improved primary PNR by 1.62\% and General Random PNR by 0.19\% after refitting. Job logs indicate that the edit used an estimated 87.5\% fewer GPU-hours than one historical full fine-tuning run. In a separate online A/B test, expert-rated GSB rose by 14.4\% and the bad-case rate fell by 18.2\% relative to the control.

The two studies illustrate why preserving general search quality requires both fitting and evaluation. Reference queries guide the update toward the base ranker's behavior. Measuring target and general rankings after export reveals whether the resulting checkpoint achieves the intended trade-off.

\clearpage
\endgroup
\begingroup
\hypersetup{urlcolor=black}
\bibliographystyle{iclr2027_conference}
\bibliography{references}
\endgroup
\clearpage
\appendix
\begingroup
\raggedbottom
\section{Details of the Vertical 1 edit}
\label{app:units}
The Vertical 1 checkpoint has 20 layers, hidden width $d=2{,}048$, feed-forward width 6,144, and 16 query heads. Its eight key/value heads each have width 128. We use all 1,317,622,804 parameters and 50 buffer values as the denominator when reporting the fraction of stored values changed at export.

\subsection{Component fits and numerical solution}
\label{app:fits}
For the head and joint fits, we scale each raw feature by its root mean square on the inner fitting set. The diagonal matrix $S$ contains these scales, each bounded below by $10^{-6}$. For raw features $\psi_i$ and coefficients $\beta$, we use $\phi_i=S^{-1}\psi_i$ and $\theta=S\beta$. The value fit uses its basis directly.

For fixed features and a positive ridge coefficient, the normal equations have a unique solution:
\begin{equation}
 (F^\top\Omega F+\mu P^\top P+\lambda I)\theta
   =F^\top\Omega b+\mu P^\top u .
\end{equation}
We use Cholesky factorization and solve the largest system in the dual.

\paragraph{Scoring head.}
With a frozen backbone, the response $\Delta z_i=h_i^\top\Delta w$ is exact before rounding. We set $\psi_i=h_i$, $\beta=\Delta w$, $u=0$, and $b_{HL}=[a_{HL}-d^0_{HL}]_+$, where $[x]_+=\max(x,0)$. A pair that already meets its margin has a target change of zero. Retaining its row in the fit discourages changes to that gap. This fit yields the independent correction $\Delta w_{\rm head}$.

\paragraph{Conditional feed-forward units.}
A head edit changes the readout weights in the same way for every input. To let a correction depend on whether a request is time-sensitive, we also repurpose eight units in the final feed-forward block. Each SwiGLU unit contributes $\silu(g_j^\top x_i)(u_j^\top x_i)v_j$. Here $x_i$ is the normalized input to the block, $g_j$ and $u_j$ are the corresponding gate and up-projection rows, and $v_j$ is the down-projection column. We replace the eight units with the lowest mean squared contribution on the calibration inputs.

We fit linear probes for a constant and seven conditions derived from input metadata. The conditions mark Vertical 1 intent alone or in combination with time sensitivity, document authority, or demand for authoritative sources. We write the probes into the gate rows. For example, a gate can distinguish two requests that share vocabulary but differ in their time sensitivity. The gates remain continuous and require no additional labels at inference.

Each new output column points in a direction that increases the latent score before normalization. Each new up-projection row lies in a 201-column basis. With the gates and output directions fixed, we estimate the score response to the new rows. We fit their coefficients jointly with a second head correction, for a total of $8\times201+2{,}048=3{,}656$ coefficients.

Removing the old units changes the scores even before we fit a correction. One solve therefore targets the contribution lost by removing those units. A second solve adds the signed residual $a_{HL}-d^0_{HL}$ to the pairwise restoration target. Unlike the independent head fit, this solve can request a smaller gap. We take the midpoint of the two solutions.

\paragraph{Attention values.}
The final token can draw on evidence at other positions through attention. Let $W_V$ denote the last layer's value projection and $x_{it}^V$ its input at token $t$. The sensitivity at that token is $g_{it}=\partial z_i/\partial(W_Vx_{it}^V)$. We differentiate with respect to activations while keeping the parameters frozen. From these sensitivities, we estimate 32 output directions and stack their scaled transposes in $D\in\R^{32\times1024}$. The update and its first-order score response are
\begin{equation}
 \Delta W_V=D^\top C,\qquad
 \Delta z_i\simeq\left\langle C,\sum_t(Dg_{it})(x_{it}^V)^\top\right\rangle_F ,
 \quad C\in\R^{32\times2048}.
 \label{eq:value}
\end{equation}
The fit has 65,536 coefficients. We set the pair target to $\clip(a_{HL}-d^0_{HL},-1,1)$ and use $u=0$. After solving in the dual, we clip each coefficient to $[-0.05,0.05]$ and cap $\|C\|_F$ at 5. These limits and the network's nonlinearities can cause the realized score changes to differ from the linear prediction.

\subsection{Calibration, bases, and export}
\paragraph{Unit selection and gates.}
For activation $a_{ij}=\silu(g_j^\top x_i)(u_j^\top x_i)$, we rank units by
$E_j=\|v_j\|_2^2\sum_i a_{ij}^2/N$ on the 6,856 inner-fit records and 16,781 reference records. We select the eight units with the lowest energies. Low average energy does not rule out a large contribution on rare inputs. With $X$ the matrix of normalized feed-forward inputs on this pool and $t$ a probe target, we solve
\begin{equation}
 (G+\eta I)p=X^\top t/N,\qquad G=X^\top X/N,\qquad
 \eta=0.1\,\operatorname{tr}(G)/d .
\end{equation}
One target is constant, giving $p_0$. The other seven are indicators for Vertical 1 requests. One marks the vertical alone. Two distinguish time-sensitive from other requests. Three combine vertical membership with high ($\geq3$), low (0--1), or unknown document authority. The last marks requests with medium or high demand for an authoritative source. We assign the gate row $p_0^\top$ to one unit and $8(p_c-0.5p_0)^\top$ to each of the seven condition units.

\paragraph{Restoration.}
Let $r_i$ be the residual after removing the old units and let $\gamma$ denote the final RMS normalization scale. Define $v=w_0\odot\gamma$, $e=v/\|v\|_2^2$, $\rho_i=(\|r_i\|_2^2/d+10^{-6})^{1/2}$ and $\bar z_i=v^\top r_i/\rho_i$. We set each new down-projection column to $e$. Its local sensitivity and the response feature of unit $j$ are
\begin{equation}
 \kappa_i=\frac{1}{\rho_i}-\frac{\bar z_i r_i^\top e}{d\rho_i^2},\qquad
 \psi_{ij}=\kappa_i\,\silu(g_j^\top x_i)B^\top x_i .
\end{equation}
The basis $B$ combines 192 principal components from the inner-fit data, eight probe directions and an extra constant direction. A unit's up row is $(B\beta_j)^\top$. We concatenate the unit features with the original $h_i$ for the joint solve. Put $r_i^\star=z_i^0-\bar z_i$. The restoration target for each pair is $r_H^\star-r_L^\star$ and the protection target $u$ is $r_i^\star$ centered by query. The signed correction adds $a_{HL}-d^0_{HL}$ only to the labeled pair targets.

\paragraph{Value directions and pair compression.}
On 770 pilot records from the inner-fit and reference pools, we compute the uncentered second moments of the score gradients at the final token and at all other nonpadding tokens separately. Dividing each matrix by its trace before summation balances the two groups. The leading 32 eigenvectors account for 99.7663\% of the resulting trace. We scale the directions by the root mean square of the original value matrix's column norms. This statistic describes the pilot sensitivities and gives no guarantee of ranking accuracy.

For each query let $A$ be its pair--document incidence matrix and let $A^\top A=U\Lambda U^\top$ use only positive eigenvalues. Replacing the pair operator and target by $\Lambda^{1/2}U^\top$ and $\Lambda^{-1/2}U^\top A^\top b$ preserves the normal equations. Stack the weighted, compressed rows and protection constraints into $Z$ with target $t$. For vectorized coefficients $c$, we solve
\begin{equation}
 (ZZ^\top+\lambda I)\alpha=t,\qquad c=Z^\top\alpha .
\end{equation}
The factorization scales with the contrast count. The rank bound of 32 holds before rounding.

\paragraph{Component settings.}
The independent head and value fits weight Vertical 1 Random four times as heavily as Vertical 1 Hard after normalizing by pair count within each collection. The joint fit uses equal weights. The respective protection and ridge multipliers $(\mu,\lambda_{\rm mult})$ are $(10,0.1)$ for the independent head, $(1,1)$ for the joint fit and $(1,1)$ for attention values. For the head and joint fits we average the centered protection losses over records. Equivalently, we divide both $P$ and $u$ in Eq.~\ref{eq:edit} by the square root of the protection record count after centering. We scale ridge by the mean diagonal of the supervised Gram matrix. The value fit uses the mean diagonal of its weighted dual Gram matrix. A fixed query hash selects 5,226 reference records for this fit. Inner validation compares value multipliers $0,0.25,0.5,1$ and selects 1. The remaining 230 stored tensors are bitwise unchanged.

\begin{table}[htbp]
\centering\small
\begin{tabular*}{\linewidth}{@{\extracolsep{\fill}}lrrr@{}}
\toprule
Component & Available entries & Changed after export & Relative norm\\
\midrule
Scoring head & 2,048 & 2,042 & 143.42\%\\
Gate projection, eight rows & 16,384 & 16,361 & 7.70\%\\
Up projection, eight rows & 16,384 & 16,378 & 52.85\%\\
Down projection, eight columns & 16,384 & 16,372 & 4.46\%\\
Value projection & 2,097,152 & 2,030,898 & 11.05\%\\
\midrule
Total & 2,148,352 & 2,082,051 & ---\\
\bottomrule
\end{tabular*}
\figcap{Vertical 1 edit. The relative norm divides the Frobenius norm of the update by that of the entire original tensor. Fitted coefficients and changed weight entries measure different quantities.}
\label{tab:footprint}
\end{table}

\section{Optimization and export checks}
\label{app:training}
From the saved coefficients and the Vertical 1 base checkpoint, we reconstructed all five edited tensors exactly. Running the base and edited rankers reproduced all 53,861 archived scores for each. This check identifies the evaluated exports. It does not test whether a ranking change is desirable.
\paragraph{Vertical 1.}
For a labeled target pair $H,L$ and a reference pair $a,b$ drawn within their respective queries, let $d_{ij}=z_i-z_j$. Both fine-tuning methods optimize
\begin{equation}
 \mathcal L=\mathbb E_{H,L}\log(1+\exp(-d_{HL}))
       +\mu\mathbb E_{a,b}\left(d_{ab}-d^0_{ab}\right)^2 .
\end{equation}
To draw a supervised pair, we first choose Vertical 1 Random or Vertical 1 Hard with probabilities 0.8 and 0.2. We then sample an eligible query uniformly and, within it, an eligible pair uniformly. Reference pairs use cached base gaps rather than satisfaction labels. Of the 8,570 target fitting records, 6,342 participate in 7,073 eligible pairs across 1,674 queries. For seeds 42, 43, and 44, Vertical 1 Random supplies 6,417, 6,397, and 6,429 of the 8,000 supervised draws. Across seeds the draws cover 4,684--4,743 distinct target records and 8,831--9,012 distinct reference records. Full FT and Masked FT use identical draws within each seed.

We use learning rates $10^{-6}$ for \fullft{} and $10^{-4}$ for \masked{}, with $\mu=0.1$ for both. An earlier inner-validation search under a different source mix selected these settings. It tested three rates and two protection coefficients per method, maximizing the smaller of the two Vertical 1 validation PNR ratios to the base at step 500. The reported runs kept these settings fixed. Their results need not reflect the best settings for this sampling ratio.

The final refits used seeds 42, 43, and 44, FP32 master weights, BF16 autocast, and a maximum sequence length of 2,048. We set AdamW's coefficients to $(\beta_1,\beta_2)=(0.9,0.999)$, $\epsilon=10^{-8}$, and weight decay to 0.01. We clipped the gradient norm at 1 and used a 6\% warmup followed by cosine decay. The latent pair loss supplied no gradient to the five cutpoint tensors or the four auxiliary readout matrices.

For \masked{}, we applied an elementwise gradient mask. After each step, we restored all unselected values to prevent changes from weight decay or momentum. In all three exports, every coordinate outside the mask matched the base.

Across the three \masked{} runs, the relative changes to the up and value projections are 0.278--0.373\% and 7.32--7.78\%, respectively (compare Table~\ref{tab:footprint}). Restricting the two methods to the same coordinates did not match their update magnitudes.

\begin{table}[htbp]
\centering\small
\begin{tabular*}{\linewidth}{@{\extracolsep{\fill}}lrrrrr@{}}
\toprule
Method & Documents & Queries & Changed (M) & Hours & Peak GiB \\
\midrule
\tableinput tables/resources.tex
\bottomrule
\end{tabular*}
\figcap{Three-seed means per 500-step refit on one GPU with 4:1 sampling. We count distinct supervised documents and queries, millions of changed BF16 values and peak allocated GPU memory. Hours cover the training loop through export and audit, excluding model loading, initial tokenization, search and evaluation.}
\label{tab:resources}
\end{table}

\paragraph{Vertical 2.}
We split 342 known training question families into three folds of 110, 115, and 117 families. For Head FT, we sampled 64 queries per step and evaluated a checkpoint every 10 steps through step 200. The learning rate reached 0.005 after a 20-step warmup and then followed cosine decay. For original grades $y_H,y_L$ and latent gap $d_{HL}$, the loss was $[y_H-y_L-d_{HL}]_+(1-\sigma(d_{HL}))$. We detached the second factor. AdamW used $(0.9,0.95)$ and zero weight decay. The seeds were 10086, 10087, and 10088.

For Direct Head Edit, we crossed replay multipliers $p\in\{5,20,50,100\}$ with ridge multipliers $r\in\{0.3,1,3,10,30\}$. Given the target Gram matrix $G$ and replay matrix $P^\top P$, the ridge shift was $r\,\operatorname{tr}(G+pP^\top P)/2048$. We tested both methods at strengths $\{1/32,1/16,1/8,1/4,1/2,3/4,1\}$. Selection favored the step-20 Head FT checkpoint at strength $1/16$ and the direct edit with $p=5$ and $r=1$ at strength $1/4$.

\section{Uncertainty and alternative weighting}
\label{app:intervals}
\begin{table}[htbp]
\centering\small\setlength{\tabcolsep}{3pt}
\begin{tabular*}{.88\linewidth}{@{\extracolsep{\fill}}llrr@{}}
\toprule
Benchmark & Comparator & $\Delta$PNR & 95\% interval\\
\midrule
\tableinput tables/intervals.tex
\bottomrule
\end{tabular*}
\figcap{Direct Edit minus each comparator in PNR units. Positive values favor the edit. Intervals use 10,000 paired query resamples within each benchmark.}
\label{tab:intervals}
\end{table}

For the Vertical 1 intervals, each bootstrap draw samples exact queries with replacement and carries all documents for a sampled query together. All models use the same draws. Within a draw, we recalculate each model's pooled PNR and average the three seed-specific ratios for each fine-tuning control before taking differences. Table~\ref{tab:intervals} reports the 2.5th and 97.5th percentiles. Queries without an eligible pair remain in the sampling population but contribute nothing to the pooled pair counts. For equal-query accuracy, the denominator is the number of eligible queries in that draw. Vertical 2 instead resamples question families for its primary held-out comparison (Section~\ref{sec:vertical2}). Intervals in both studies condition on the selected models and observed seeds. They do not include variation from future training runs, adaptive selection, or distribution shift. We do not adjust for multiple comparisons.

\begin{table}[htbp]
\centering\small\setlength{\tabcolsep}{4pt}
\begin{tabular*}{.88\linewidth}{@{\extracolsep{\fill}}lrr@{}}
\toprule
Benchmark & Full FT & Masked FT\\
\midrule
\tableinput tables/seed_sd.tex
\bottomrule
\end{tabular*}
\figcap{Sample standard deviation of PNR across three seeds for each fine-tuning method. \base{} and \edit{} each have a single export.}
\label{tab:sd}
\end{table}

\section{Additional Vertical 1 evidence}
\label{app:v1extra}
\subsection{Benchmark construction and fine-tuning controls}
\label{app:v1design}
All four benchmarks come from Tencent Yuanbao Search. Vertical 1 Random samples queries assigned to the target vertical. General Random samples all intents, including Vertical 1. To construct Vertical 1 Hard and General Hard, the evaluation team reviewed past ranking failures and sampled similar query--document records from traffic. The Hard collections can have fewer candidates or larger grade differences. A higher PNR on a Hard collection need not mean that the underlying requests were easier for the production ranker. The two general benchmarks overlap.

\paragraph{Judgments.}
A model graded both Vertical 1 benchmarks. Human assessors graded both general benchmarks. All four use the same four-grade satisfaction scale, which reflects relevance, quality, timeliness, and authority. A higher grade indicates a stronger preference.

\begin{table}[htbp]
\centering\small
\begin{tabular*}{.98\linewidth}{@{\extracolsep{\fill}}lrrrr@{}}
\toprule
Benchmark & Fit documents & Eval.\ documents & Eval.\ queries & Eligible pairs\\
\midrule
\tableinput tables/samples.tex
\bottomrule
\end{tabular*}
\figcap{Vertical 1 fitting and evaluation sets. Document counts refer to query--document records within each benchmark. We evaluated the held-out portions of both vertical benchmarks and the full general benchmarks.}
\label{tab:sets}
\end{table}

\paragraph{Data splits.}
A fixed hash of each normalized query assigned a nominal 30\% of queries from the two vertical collections to fitting. Queries present in both collections received the same assignment. We excluded queries in either general benchmark from fitting. We split the 8,570 target records into 6,856 for initial fitting and 1,714 for validation, then refit on all 8,570. A separate pool of 16,781 records from 2,400 reference queries supplied base responses for fitting. Its normalized queries were disjoint from all four benchmarks (Table~\ref{tab:sets}).

No Vertical 1 evaluation query entered the edit equations. Aggregate evaluation results did inform earlier component choices, so the evaluation is retrospective. We selected the fine-tuning controls on inner validation data. We do not know whether earlier training of the base checkpoint included any evaluation queries.

\paragraph{Methods.}
All three updates started from the same checkpoint (\base{}). \edit{} denotes the complete Vertical 1 Scalpel Edit. Full fine-tuning (\fullft{}) allowed updates to all parameters. Masked fine-tuning (\masked{}) could change only the 2,082,051 coordinates where the exported edit differed from \base{}. We restored all other coordinates after each step and verified their equality at export.

\paragraph{Fine-tuning data.}
Each of the 500 AdamW steps \citep{adamw} used 16 labeled target pairs for the logistic ranking loss and 16 reference pairs for the penalty on changes to base score gaps. The controls used identical draws within each seed and retained the settings from the earlier validation search (Appendix~\ref{app:training}).

We sampled supervised pairs from Vertical 1 Random and Vertical 1 Hard in a 4:1 ratio. The independent head and value fits used the same ratio for their source weights. The joint fit gave the two sources equal weight. Editing and fine-tuning also differed in their targets and within-source weighting.

\subsection{Which components change the result?}
\label{sec:ablation}
We evaluated subsets of the deployed edit by restoring selected components to their base weights without refitting. H denotes the blended scoring head (2,042 changed values), U the eight conditional feed-forward units (49,111), and V the attention value projection (2,030,898). Even when U is absent, H retains the head correction fitted jointly with U. Before each evaluation, we verified all 235 tensors against their source checkpoints.

We first evaluated H, HU, and V alongside \base{} and the complete edit. After inspecting H and HU, we added U, HV, and UV to cover all eight combinations. The subset comparisons are therefore exploratory.

\begin{table}[htbp]
\centering\small\setlength{\tabcolsep}{2pt}
\begin{tabular*}{.99\linewidth}{@{\extracolsep{\fill}}lrrrrrrrr@{}}
\toprule
Benchmark & Base & H & U & V & HU & HV & UV & HUV\\
\midrule
\tableinput tables/components.tex
\bottomrule
\end{tabular*}
\figcap{PNR for all subsets of the Vertical 1 edit. HUV denotes Direct Edit. HUV minus HU measures the effect of adding V to the edited head and units. V minus Base measures the effect of V alone.}
\label{tab:components}
\end{table}

The benefit of the value update varied by benchmark (Table~\ref{tab:components}). HUV had the highest PNR on Vertical 1 Random. HU had higher PNR than HUV on the other three benchmarks, although it changed only 2.46\% as many stored values.

Adding V raised the PNR point estimate on Vertical 1 Random and lowered it on Vertical 1 Hard for each starting configuration: Base, H, U, and HU (Figure~\ref{fig:component}). For HU, the changes were $+0.0607$ on Random ($[-0.0236,0.1471]$) and $-0.0435$ on Hard ($[-0.1774,0.0890]$). All eight paired intervals included zero. The comparisons reuse the same queries and weights, so the repeated direction does not constitute independent evidence.

\begin{figure}[!ht]
\centering\includegraphics[width=\linewidth]{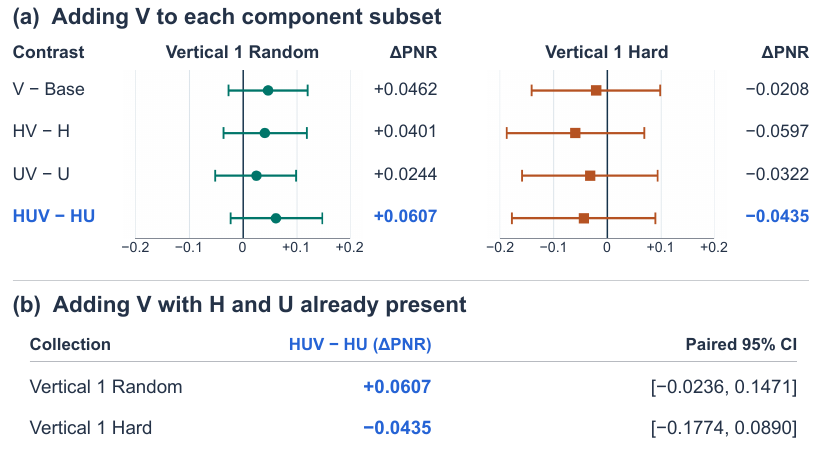}
\figcap{Change in PNR after adding V without refitting. (a) Each row holds the other components fixed. The four point estimates are positive on Vertical 1 Random and negative on Vertical 1 Hard. All eight 95\% intervals from 10,000 paired query resamples include zero. (b) The highlighted comparison adds V to the edited head and units (HUV minus HU).}
\label{fig:component}
\end{figure}

\subsection{What the aggregate score hides}
\label{sec:pairs}
A net gain can mask changes in both directions. We assign each pair a credit of $c=1$ for a correct order, $1/2$ for a tie, and 0 for an incorrect order. For $\delta=c_{\rm updated}-c_{\rm base}$, a pair contributes $[\delta]_+$ to gains and $[-\delta]_+$ to losses. The difference between total gains and losses measures the change in the effective number of correct pairs. Figure~\ref{fig:changes} reports both quantities per 1,000 eligible pairs.

\begin{figure}[htbp]
\centering\includegraphics[width=\linewidth]{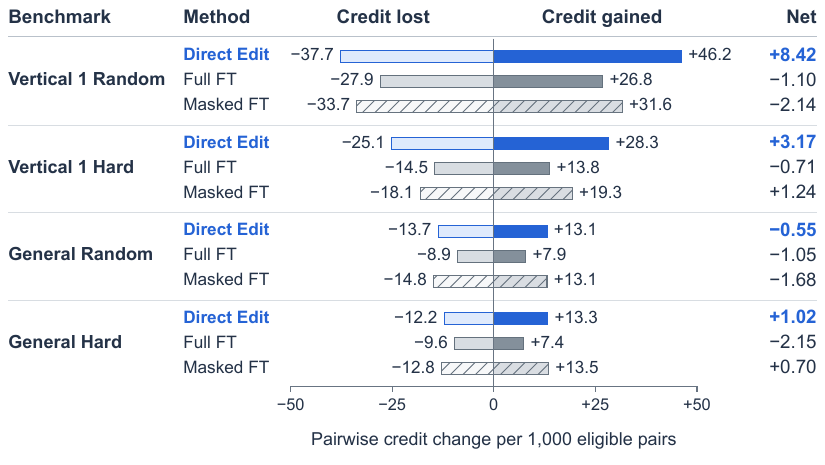}
\figcap{Pairwise credit lost (left) and gained (right) per 1,000 eligible pairs relative to the same base. Entering or leaving a tie changes credit by 0.5. Net changes use unrounded totals. Fine-tuning results average three seeds.}
\label{fig:changes}
\end{figure}

On Vertical 1 Random, \edit{} gained 449.5 units of credit and lost 367.5 across 9,738 eligible pairs. The net gain of 82 raised pooled accuracy from 76.78\% to 77.62\%. On Vertical 1 Hard, gains of 28.27 and losses of 25.10 per thousand pairs yielded a net gain of 3.17. The corresponding net changes were $+1.24$ for \masked{} and $-0.71$ for \fullft{}.

On General Random, \edit{} gained 13.13 and lost 13.68 effective correct pairs per thousand. \fullft{} changed about 217 million stored values on average, yet gained only 7.90 and lost 8.95 per thousand. The larger weight footprint thus coincided with less movement in pairwise credit on this benchmark.

\paragraph{Which pairs account for the gain?}
On Vertical 1 Random, the 3,379 pairs whose grades differed by at least two levels accounted for 56 of the 82 net correct pairs. The remaining 6,359 pairs differed by one grade and contributed 26 net correct pairs. The gain per thousand pairs was 16.57 for the larger grade differences and 4.09 for the smaller ones.

\paragraph{What happened on queries the base already ranked well?}
We grouped queries by the fraction of available credit the base earned. The edit gained 68 effective correct pairs on 122 queries where the base earned less than half the available credit. It gained another 59 on 605 queries where the base earned at least half but less than full credit. On the remaining 326 queries, the base ordered every eligible pair correctly and the edit lost 45 effective correct pairs. The starting scores limit the possible gains and losses in each group.

\paragraph{Does the gain persist with equal weight per query?}
For each query with at least one eligible pair, we divided total credit by the number of eligible pairs. We then averaged these fractions across queries (Table~\ref{tab:macro}). On Vertical 1 Random, \edit{} exceeded \base{} by 0.59 percentage points, with an interval of $[-0.12,1.30]$. Its gains over \fullft{} and \masked{} were 0.75 and 0.98 points, with intervals of $[0.07,1.44]$ and $[0.36,1.59]$, respectively.

Vertical 1 Hard illustrates why weighting matters. Of 2,703 eligible queries, 1,910 had only two or three candidates. These short lists lost 8.5 net correct pairs, while longer lists gained 28.5. Pooled PNR rose, but equal-query accuracy fell from 84.76\% to 84.72\%. The edit trailed \masked{} by 0.15 percentage points on this measure (95\% interval for edit minus control $[-0.70,0.41]$). These comparisons are exploratory.

\begin{table}[htbp]
\centering\small\setlength{\tabcolsep}{2pt}
\begin{tabular*}{\linewidth}{@{\extracolsep{\fill}}lrrrrr@{}}
\toprule
Benchmark & Eligible queries & Base & Direct Edit & Full FT & Masked FT\\
\midrule
\tableinput tables/macro.tex
\bottomrule
\end{tabular*}
\figcap{Equal-query accuracy (\%). Each query with at least one eligible pair receives equal weight regardless of list length. A tied pair earns half credit.}
\label{tab:macro}
\end{table}

\subsection{How individual rankings changed}
\label{sec:cases}
We selected these examples after evaluation to illustrate how pairwise gains and losses affect a ranked list. We paraphrase the queries and documents but report the scores recorded for the base and edited Vertical 1 checkpoints. The grades come from the model labeler. Ranks refer to the archived candidates for each query.

\paragraph{A correction on a held-out query.}
In Figure~\ref{fig:case-pairs}a, the score of the skill reference rose from 1.891 to 2.688. The overview's score fell from 2.281 to 2.234. Subtracting the latter from the former gives a gap of $-0.390$ before editing and $+0.454$ afterward, using the displayed scores. The reference moved from second to first among three documents. These gaps come from exported scores, not the latent scores used in fitting.

\paragraph{A regression on a held-out query.}
For the query about the cost of a cosmetic item in Figure~\ref{fig:case-pairs}b, both documents gained score. The inventory description (grade 1) rose from 2.797 to 2.984. The unrelated catalogue (grade 0) rose from 2.625 to 3.312, overtaking the description. The catalogue moved from fifth to second among six documents.

\paragraph{An unresolved entity mismatch on a fitting query.}
A player asked about a missing cosmetic effect. The score for the official instructions on claiming the effect (grade 3) rose from 1.609 to 2.312, moving the page from fifth to third. A page about a similarly named item in a related product (grade 0) retained first place. Its score rose from 2.375 to 2.594. The edit narrowed the gap but did not resolve the entity mismatch. The scores alone cannot identify which component caused the change.

\subsection{Pre-release comparison with the production ranker}
\label{sec:lists}
The pairwise benchmarks compare an update with its base checkpoint. The pre-release evaluation asks a different question: Does the new ranker produce better lists than the ranker currently in production? For each of two releases, the team froze the candidate checkpoint and evaluated it on 2,000 independent, deduplicated queries. The team withheld these queries from training, editing, and model selection. Retrieval, candidate documents, and fusion remained fixed within each comparison.

A model judge compared the two lists for each query. It rated the candidate list as better (Good), comparable (Same), or worse (Bad) than the incumbent's list. Two lists can be comparable even if they rank documents differently. For the released Vertical 1 edit, the judge preferred the edited list on 152 queries and the incumbent's list on 97. It rated the remaining 1,751 pairs of lists as comparable. Dividing the 55 net wins by all 2,000 queries gives a net preference of $+2.75\%$ (95\% interval $[+1.20\%,+4.30\%]$, Table~\ref{tab:lists}).

Human reviewers checked 200 judgments and agreed with the overall direction of the result. The records do not specify the human outcome counts, agreement on individual queries, or list presentation order.

\begin{table}[htbp]
\centering\small
\begin{tabular*}{.97\linewidth}{@{\extracolsep{\fill}}lrrrrrr@{}}
\toprule
Candidate & Good & Same & Bad & Net (\%) & 95\% interval (\%) & $p$\\
\midrule
\tableinput tables/list_quality.tex
\bottomrule
\end{tabular*}
\figcap{Pre-release Good/Same/Bad judgments by release. Intervals use 100,000 query-level resamples from the empirical outcome proportions. The last column reports an exact two-sided sign test conditional on decisive judgments.}
\label{tab:lists}
\end{table}

Each release had its own incumbent. The difference between rows therefore does not estimate the advantage of one edit over the other. The offline \base{} and fine-tuning controls were not part of these comparisons. Section~\ref{sec:online-ab} reports the separate A/B test on production traffic.

\section{Additional Vertical 2 evidence}
\label{app:v2extra}
\subsection{Question families and candidate selection}
\label{app:v2selection}
\paragraph{Evaluation by original question.}
Several queries can express the same underlying question. We grouped known rewrites from both Vertical 2 collections into question families and assigned each family to a single development fold. We excluded fitting records from these collections if their mappings were missing or ambiguous. The shared fitting pool contained 14,225 records from seven sources: 9,293 from the two vertical collections and 4,932 from auxiliary and replay sources.

The primary held-out collection contains 10,129 documents with model-assigned satisfaction grades, 749 queries, and 693 families. No known family appears in both the fitting pool and the primary held-out collection. The latter contributes 26,933 eligible pairs. The secondary collection covers 717 held-out families.

\paragraph{Two head updates.}
Head FT uses AdamW to minimize a pairwise hinge loss on the original training grades. A focal weight reduces the influence of pairs that the model already orders confidently. Replay examples enter the loss with their labels.

Direct Head Edit fits margin shortfalls on frozen features and balances the loss by query. Its target combines multiple label sources with a term that gives more weight to the first ten results. On Chinese and English replay examples, the objective penalizes departures from the base ranker's relative scores. The two methods share a fitting pool but differ in targets, source weights, and replay losses.

\paragraph{Selection.}
We evaluated 20 candidate updates per method at seven strengths. At strength $\alpha$, we evaluated $\bfcast(w_0+\alpha(w_{\rm candidate}-w_0))$. We pooled out-of-fold pairs across three development folds and computed PNR for each seed before averaging. A setting had to improve primary PNR, match or exceed base PNR on the secondary collection, and retain at least 99.5\% of base PNR on each of four replay panels (two Chinese and two English). We selected the qualifying setting with the highest primary PNR, falling back to the base if none qualified. General Random played no role in this selection.

\begin{figure}[htbp]
\centering\includegraphics[width=\linewidth]{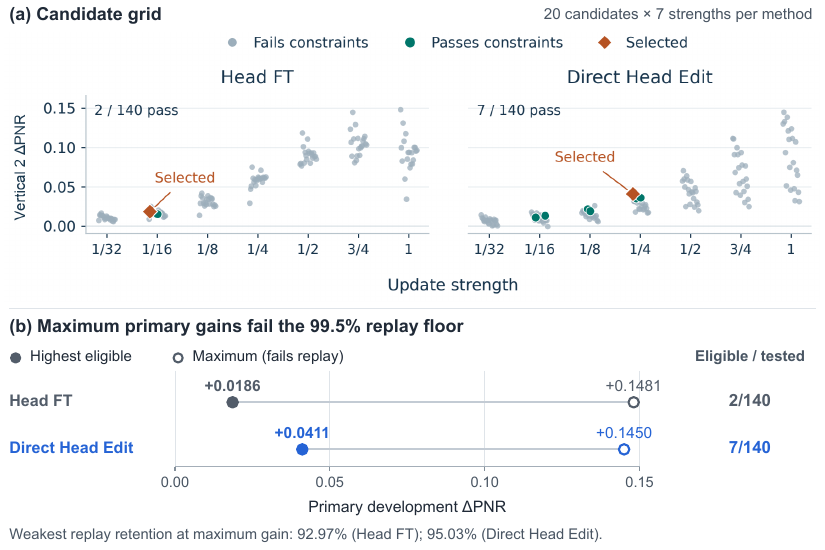}
\figcap{Vertical 2 development selection. (a) Each point represents one candidate at one strength. Horizontal offsets separate overlapping points. (b) For each method, the largest primary gain failed the 99.5\% replay requirement. Filled markers indicate the largest gain among qualifying settings.}
\label{fig:selection}
\end{figure}

The settings with the largest primary gains also reduced replay PNR (Figure~\ref{fig:selection}). The Head FT setting with the largest primary gain ($+0.1481$ PNR) retained only 92.97\% of base PNR on its weakest panel. The corresponding direct edit gained 0.1450 and retained 95.03\%. At the 99.5\% threshold, 2 of 140 Head FT settings and 7 of 140 direct edits qualified. The selected Head FT setting gained 0.0186 PNR in development. The selected direct edit gained 0.0411 and retained 99.5002\% on its weakest panel. These counts describe the tested grid, not the success rate of future edits.

\paragraph{Post-refit checks.}
The separate General Random check allowed a drop of at most 0.03 from the unrounded base PNR of 4.323855. We checked all three Head FT exports. The general sample contained 21,105 records, eight fewer than in Vertical 1. Both the samples and the checkpoints differed, so we compared methods within each study. For the paired interval on the primary collection, we resampled entire question families but counted pairs only within individual queries.

\subsection{Sensitivity to the replay threshold}
\label{sec:vertical2-budget}
We repeated selection at six thresholds from 99\% to 100\%, including the original 99.5\% requirement. This post hoc analysis reused the same 280 settings, question families, and archived BF16 predictions. The primary collection still had to improve, and the secondary collection could not decline. Each replay panel had to meet the chosen threshold. We selected heads using only out-of-fold results. We then retrieved their refit scores and checked General Random for each seed without revisiting the selection.

\begin{figure}[htbp]
\centering\includegraphics[width=\linewidth]{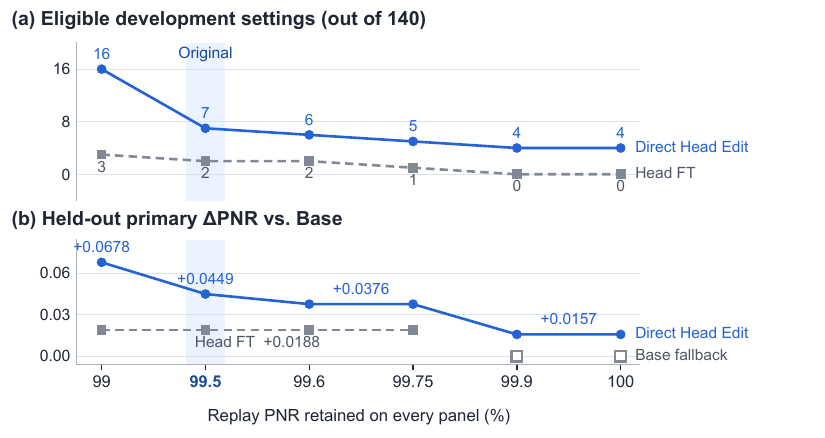}
\figcap{Sensitivity to the fraction of base PNR required on every replay panel. (a) Eligible settings out of 140 per method. (b) Change in held-out primary PNR after refitting. The six thresholds appear as equally spaced categories. Shading marks the original 99.5\% threshold. At 99.9\% and 100\%, no Head FT setting qualified. Open squares denote fallback to the base, with zero gain by definition.}
\label{fig:vertical2-budget}
\end{figure}

Raising the threshold from 99.5\% to 99.6\% changed the selected direct edit and reduced its held-out gain from 0.0449 to 0.0376 (Figure~\ref{fig:vertical2-budget}). At both 99.9\% and 100\%, no Head FT setting qualified. Four direct edits remained eligible, and the selected edit gained 0.0157. Every selected head passed the separate General Random check (Table~\ref{tab:vertical2-budget}).

The original Chinese and English replay panels contained only 472 and 720 eligible pairs, respectively. Changing one correct order to a tie would reduce a single model's PNR by 0.86\% and 0.70\% on these panels. A single pair can therefore determine whether a setting qualifies. The sensitivity results apply to the archived candidates and evaluations.

\begin{table}[htbp]
\centering\small\setlength{\tabcolsep}{4pt}
\begin{tabular*}{\linewidth}{@{\extracolsep{\fill}}lrrrrrr@{}}
\toprule
Replay & \multicolumn{2}{c}{Dev.\ eligible} & \multicolumn{2}{c}{Held-out $\Delta$PNR} & \multicolumn{2}{c}{Worst general $\Delta$PNR}\\
\cmidrule(lr){2-3}\cmidrule(lr){4-5}\cmidrule(lr){6-7}
retained (\%) & Head FT & Edit & Head FT & Edit & Head FT & Edit\\
\midrule
\tableinput tables/vertical2_budget.tex
\bottomrule
\end{tabular*}
\figcap{Post hoc sensitivity to the development replay threshold. Counts are out of 140 settings per method. Held-out changes are absolute differences from base PNR, averaged across seeds for Head FT. The last two columns show the worst General Random change across selected exports for each method. The lower limit for this check is $-0.03$. Base denotes fallback without an update. Bold marks the original threshold.}
\label{tab:vertical2-budget}
\end{table}

\subsection{Can the solver explain the difference?}
\label{sec:solver}
The two methods differ in both objective and solver. To examine the solver in isolation, we revisited two diagnostics conducted on earlier query-based splits rather than the question-family splits above.

In the head diagnostic, full-batch Adam \citep{adam} and Cholesky used identical frozen features, target gaps, replay penalties, and ridge coefficients. With a replay multiplier of 5 and a ridge multiplier of 0.3, the relative distance between the updates after 4,096 Adam steps was $2.67\times10^{-8}$. All 2,048 entries agreed after BF16 export.

In the attention diagnostic, both solvers optimized the same 262,144 coefficients in a fixed value subspace. The exports differed numerically. On 814 held-out queries, the four-grade PNR difference for Adam minus Cholesky was $+0.0008$ (95\% paired query interval $[-0.0076,0.0089]$). Both candidates failed the replay criteria. These diagnostics do not establish general solver equivalence. They do show why the selected head comparison cannot isolate the effect of the solver.

\section{Cost accounting for the Vertical 1 update}
\label{app:cost}
We compared the released Vertical 1 edit with one earlier full fine-tuning run in the same model lineage. Job logs yield estimates of 1.90 and 15.23 GPU-hours, respectively (Table~\ref{tab:cost}). The 500-step Full FT and Masked FT controls instead compare ranking quality when all methods draw from the same data pool. Table~\ref{tab:resources} reports their resource use separately.

\paragraph{Data and weights.}
The edit used 8,570 target records, 89.0\% fewer than the 78,155 in the historical run. Including reference data, the input pools contained 25,351 and 220,029 records before resampling, a reduction of 88.5\%. After export, 2,082,051 stored values (0.158\%) differed from the base.

\paragraph{Estimating GPU-hours.}
For each operation, we multiplied elapsed hours by the number of allocated GPUs and summed the products across operations. For parallel operations, we used the slowest shard and extrapolated its completion time from the last observed processing rate.

The historical run comprised 600 steps of 384 examples on 32 GPUs. Replaying its sampler yielded 230,400 document presentations, including repeats, and 71,075 distinct target records. We counted the entire run even though a later model inherited the checkpoint at step 150.

The edit estimate includes feature extraction, sensitivity estimation, fitting, and two rounds of candidate evaluation. We attributed the entire shared feature pass to the edit, including 45,291 evaluation records processed alongside the fitting pool. Each evaluation round used 1,714 validation records and 512 reference records. The estimate also allows for input preparation, completion of the final fits, weight composition, export, and verification.

\begin{table}[!ht]
\centering\small\setlength{\tabcolsep}{4pt}
\begin{tabular*}{.95\linewidth}{@{\extracolsep{\fill}}lrrr@{}}
\toprule
Resource & Historical full fine-tuning & Direct Edit & Reduction\\
\midrule
\tableinput tables/cost.tex
\bottomrule
\end{tabular*}
\figcap{Resource use per Vertical 1 update. Record counts refer to input pools before resampling. GPU-hours are estimates from job logs. Reductions use unrounded values.}
\label{tab:cost}
\end{table}

\paragraph{Scope of the comparison.}
The estimated difference was 13.33 GPU-hours, or 87.5\%. The jobs differed in data, objectives, and device allocations, so the comparison does not isolate the solver's contribution. Neither total includes other runs, model fusion, or formal evaluation. GPU-hours measure allocated compute, not elapsed time or the monetary cost of a release.

\endgroup
\end{document}